%% file: main.tex
\documentclass[10pt,conference]{IEEEtran}
\IEEEoverridecommandlockouts

\usepackage{cite}
\usepackage{amsmath,amssymb,amsfonts}
\usepackage{algorithmic}
\usepackage{graphicx}
\usepackage{textcomp}
\usepackage{xcolor}
\usepackage{colortbl}
\usepackage{tabularx}
\usepackage{booktabs}
\usepackage{multirow}
\usepackage{hyperref}
\usepackage{url}
\usepackage[most]{tcolorbox}

\def\BibTeX{{\rm B\kern-.05em{\sc i\kern-.025em b}\kern-.08em
    T\kern-.1667em\lower.7ex\hbox{E}\kern-.125emX}}

\newif\ifano
\anotrue %

\tcbset{
  chasebox/.style={
    enhanced,
    breakable,
    frame hidden,
    sharp corners,
    colback=black!5,
    borderline west={1.2pt}{0pt}{black!40},
    left=7pt, right=7pt, top=6pt, bottom=6pt,
    boxsep=0pt,
    before skip=8pt, after skip=8pt,
    fontupper=\small,
    parbox=false
  }
}

\newtcolorbox{implicationbox}{
  chasebox,
  before upper={{\sffamily\bfseries\scriptsize IMPLICATIONS FOR PRACTICE}\par\smallskip\noindent}
}

\newtcolorbox{futureworkbox}{
  chasebox,
  colback=black!3,
  no borderline,                              %
  borderline west={1.2pt}{0pt}{black!60},
  before upper={{\sffamily\bfseries\scriptsize DIRECTIONS FOR FUTURE RESEARCH}\par\smallskip\noindent}
}

\begin{document}

\title{The Last Line of Code! Reconstituting the Role of Software Engineers in Agentic Coding\\
}

\author{

\IEEEauthorblockN{
Adam Alami\IEEEauthorrefmark{1},
Waleed Abdeen\IEEEauthorrefmark{2},
Abhishek Tiwari\IEEEauthorrefmark{1}
}

\IEEEauthorblockA{
\IEEEauthorrefmark{1}
\textit{M{\ae}rsk Mc-Kinney M{\o}ller Institute, University of Southern Denmark},
Denmark
}

\IEEEauthorblockA{
\IEEEauthorrefmark{2}
\textit{Department of Computer Science, Aarhus University},
Aarhus, Denmark
}

}

\maketitle

\begin{abstract}

As more and more coding work is delegated to generative artificial intelligence (AI), the last line of code written by a human engineer may be closer than we think. For a profession whose contributions have long been made visible, and judged, through code, this is a fundamental shift. Research on this shift is growing but we still know little about how the software engineer's role is reconstituted when coding is no longer its defining activity. We investigate changes in engineers' work, team identity, and team relationships, and the organizational conditions associated with these changes. We conducted a two-phase qualitative study of agentic coding, where engineers delegate code production to AI agents. Phase I is a case study of ten engineers in a software development company, and Phase II comprises eight interviews with engineers from other organizations. We found that the role moves from visible output, the code itself, to less visible work, namely directing the agent, answering for code the engineer did not write, and deciding what the agent may and may not do. We capture this shift in the \emph{Sandwich Model}, in which the role reconstitution sits between two layers that press on it. The upper layer is psychological. Engineers are renegotiating who they are, as the code is no longer their own creation, as they move into managing agents, and as AI use becomes contested within their teams. The lower layer is organizational. Companies push for adoption while governance remains unclear, leaving it to individual engineers. Where the two layers meet, engineers carry ownership of the code from above and responsibility for compliance from below, and much of their time goes into evaluating the agent's output. We contribute an empirical account of this reconstitution and the \emph{Sandwich Model}, a lens for understanding the reconstitution as it emerges and for identifying the areas where engineers need support.

\end{abstract}

\begin{IEEEkeywords}
AI4SE, AI Adoption, Software Engineering, AI-Assisted Coding, Agentic Coding, Human Aspects.
\end{IEEEkeywords}

\input{introduction.tex}

\input{related.tex}
\input{methods}
\input{findings.tex}
\input{discussion.tex}
\input{conclusion.tex}

\section*{Generative-AI use}

\noindent We used Paperpal.ai to improve text after drafting and Claude Opus 5.5 to brainstorm and as a search aid. The work is ours, including design, execution, and writing.

\section*{Acknowledgment}

\noindent We thank the participating organization and all interviewees. This work is supported by the Innovation Fund Denmark for the project AI4SE1DK (4354-00006B).

\bibliographystyle{ieeetr}
\bibliography{references}

\end{document}

%% file: introduction.tex
\section{Introduction}
\label{sec:introduction}

\noindent Generative artificial intelligence (AI) is becoming embedded in software development. The DORA report \emph{State of AI-assisted Software Development 2025} reports that 90\% of respondents use AI in their workflows and more than 80\% perceive productivity improvements~\cite{dora2025}. Tools such as Claude Code, Codex, and GitHub Copilot enable engineers to delegate parts of code production, making AI adoption a concern for both individual practice and organizational strategy~\cite{russo2024navigating,jensen2025managing}. This delegation raises a question beyond productivity. When engineers contribute less through directly writing code, how do they establish what their role entails and where their professional value lies?

This question exposes a longstanding tension between the breadth of software engineering (SE) and the visibility of its contributions. SWEBOK encompasses requirements, design, construction, testing, maintenance, and management, among other areas of practice~\cite{swebok2024}. Foundational accounts likewise locate the intellectual demands of engineering beyond the production of program code. Brooks distinguished the essential difficulties of developing a conceptual software structure from those associated with its representation~\cite{brooks1987no}. Naur understood programming as building a theory of the problem and its solution, with program text alone insufficient to capture that understanding~\cite{naur1985programming}. These accounts establish that an engineer's contribution includes understanding, judgment, and decisions that are only partially visible in the resulting code.

Nevertheless, code provides a visible basis on which engineering competence and contribution can be judged. In recruitment, programming interviews make code production a prominent site of candidate assessment~\cite{behroozi2020debugging,behroozi2020stress}. In social coding environments, visible contributions and activity histories inform impressions of developers and their expertise~\cite{marlow2013activity,marlow2013impression,dabbish2012social,alami2019affiliated}. These settings do not encompass every way engineering work is evaluated, but they illustrate how code and its attributed authorship can serve as evidence of professional capability. AI-mediated production complicates this relationship, because an engineer may deliver code whose implementation they delegated, while contributing through problem formulation, contextualization, evaluation, and integration. The resulting artifact alone may therefore reveal little about the nature and extent of the engineer's contribution.

Existing research shows that AI adoption depends on the fit between tools, engineering practices, and organizational conditions~\cite{russo2024navigating,kemell2025still}. Studies of AI-assisted development also document shifts in practitioners' effort toward interpreting, directing, and verifying generated output~\cite{barke2023grounded,vella2026impact,fan2026help}. These studies describe changes engineers' activities. Such changes, however, do not by themselves explain how engineers negotiate what they are expected to contribute, which decisions they retain, and what they remain responsible for when implementation is delegated. We use \emph{role} to encompass these expectations, responsibilities, and decision authority. Understanding role reconstitution therefore requires examining how engineers retain, relinquish, and assume aspects of their work, and how they make sense of their professional contribution within these arrangements. We ask:

\smallskip

\begin{quote}

\noindent \textbf{RQ1 (Role reconstitution):} \emph{How do software engineers reconstitute their role as they delegate coding work to AI?}

\smallskip

\noindent \textbf{RQ2 (Lived reconstitution):} \emph{How do software engineers experience this reconstitution in relation to their professional identity and relationships within the team?}

\smallskip

\noindent \textbf{RQ3 (Organizational influences):} \emph{How do organizational expectations and constraints shape the reconstitution of the software engineer's role?}
\end{quote}

\smallskip

Our RQs are conceptually aligned. \textbf{RQ1} examines what changes in the work itself, that is, how engineers reconstitute their role as code production moves to AI agents. \textbf{RQ2} complements it by examining how engineers experience this reconstitution, and what it means for their professional identity and their relationships with colleagues. Because such reconstitution does not happen in a vacuum, \textbf{RQ3} examines how the organizational context, with its expectations and constraints, shapes it. Together, the RQs capture the reconstitution at three levels, namely the \emph{practice}, the \emph{person} and the \emph{organization}.

To address our RQs, we adopted a two-phase, practitioner-informed research design. First, we conducted a case study at a software development services provider that had initiated enterprise-wide AI adoption in its SE workflows in early 2025, with integration ranging from exploratory use to agentic workflows. In the second phase, we recruited eight engineers from outside the case organization who used agentic AI in their coding workflows. These interviews examined whether, and how, the patterns identified in the case extended beyond its organizational setting to other practitioners who delegate code production to AI agents.

We found that software engineers reconstitute their role \emph{under pressure} from two directions. In practice (\textbf{RQ1}), engineers shift from writing code to directing the agent, specifying and curating context before delegating, answering for code they did not write, and holding the boundary of judgment over what the agent may do. This reconstitution is pressed from above by an identity in renegotiation (\textbf{RQ2}). Engineers mourn the craft and fear the erosion of their skills, while others relocate their satisfaction elsewhere, and they find themselves repositioned in a hierarchy in which the agent sits below them and junior colleagues lose the rung they would have learned on. From below, it is pressed by an imperfect organizational adoption (\textbf{RQ3}) that pushes engineers to use AI while constraining the means to do so, and that devolves governance to the individual. We capture this dynamic in the \textbf{\emph{Sandwich Model}}. Its point of compression is accountability, as engineers carry ownership of the code from above and responsibility for compliance from below, while authorship has moved to the agent. The Phase~II interviews indicate that these patterns extend beyond the case organization, while taking forms shaped by local context.

We contribute: (1) empirical findings of how software engineers reconstitute their role in agentic coding, grounded in an industrial case study and examined for transferability with practitioners from other organizations; (2) the \emph{Sandwich Model}, a conceptual model which explains this reconstitution as taking place between the pressure of identity renegotiation and the pressure of organizational adoption, rather than as a matter of tool use alone; (3) the identification of accountability without authorship as the point where these pressures converge, which helps explain why review, not code generation, becomes the bottleneck; and (4) implications for organizations adopting agentic AI, notably the risk of devolving governance and learning to individual engineers, and of eroding the pathway through which junior engineers develop.

%% file: related.tex
\section{Related Work}
\label{sec:related}
\noindent Studies of AI-assisted programming show that generating code reorganizes human activity around the tool. Barke et al. distinguish acceleration and exploration in programmers' interactions with code-generating models~\cite{barke2023grounded}. Studies of agentic development document continued human intervention in repository tasks~\cite{kumar2025ai} and changes in workflow as automation increases~\cite{chen2026code}. Analysis of conversational programming also highlights the continuing role of expertise when programmers engage less directly with program text~\cite{sarkar2025vibe}. These studies motivate examining the work through which engineers direct, interpret, and integrate generated output.

Recent research has developed more explicit accounts of supervision. Vella and Blincoe describe supervisory engineering in a longitudinal survey~\cite{vella2026impact}, while Park et al. propose a framework for the work surrounding delegation to coding agents~\cite{park2026work}. Choudhuri et al. examine developers' preferred boundaries of AI autonomy~\cite{choudhuri2026you}, and verification burden has become a distinct concern~\cite{vella2026impact}. This evidence provides a basis for understanding changing activity. It also raises questions about how activity becomes an expected responsibility, how authority to intervene is exercised, and how engineering contributions are recognized when implementation is delegated.

The professional consequences of generative AI are already an explicit focus of empirical research. Feng et al. examine the allocation of agency and professional growth across career stages~\cite{feng2026junior}. Schmitt et al. investigate occupational identity tensions and protective responses~\cite{schmitt2025tensions}, while Tavantzis et al. analyze experiences of displacement in software work~\cite{tavantzis2026out}. Melegati further articulates a research agenda centered on professional roles and identity~\cite{melegati2026role}. These accounts establish the relevance of ownership, competence, and professional meaning. Our focus is the process through which delegation arrangements become enacted and contested expectations of a software engineer, including arrangements that preserve existing responsibilities or are subsequently reversed.

Organizational studies of generative AI adoption show that use depends on compatibility with work practices~\cite{russo2024navigating}, organizational constraints~\cite{kemell2025still}, and evolving expectations~\cite{jensen2025managing}. To examine role reconstitution within these conditions, delegation theory offers concepts for analyzing the allocation and coordination of work with agentic artifacts~\cite{baird2021next}. Barley's account of technological change directs attention to role interactions through which local arrangements develop~\cite{barley1986technology}. Job crafting provides a complementary lens for deliberate changes to work boundaries~\cite{wrzesniewski2001crafting}, while a system view of AI use places such actions within wider organizational relations~\cite{anthony2023collaborating}. These perspectives support examining both engineers' agency and the limits placed on it.

Prior work examines the human side of AI-assisted and agentic development largely one level at a time, focusing on the interaction between developers and tool, the professional consequences for the individual, or the organizational conditions of adoption. Less is known about how these levels bear on one another as engineers delegate code production to agents. Our study differs in two ways. First, we examine role reconstitution as a process that unfolds and is contested in practice, rather than as a set of activities or outcomes. Second, we examine it across the work, the person and the organization within a consolidated account. 

%% file: methods.tex
\section{Methods}
\label{sec:methods}

\noindent We adopted a sequential two-phase study design. In Phase I, we conducted a case study~\cite{yin2018case} to investigate the phenomenon within a bounded organizational setting, a large software development services provider. Phase II examined the transferability and boundaries of the findings beyond the case study setting~\cite{runeson2009guidelines}. We recruited eight practitioners from outside the case who used agentic AI in their coding workflows to examine whether the case-derived patterns hold outside the case and to identify accounts that corroborated, challenged, or extended our initial interpretations.

\subsection{Phase I: Case Study}

\paragraph*{Case Selection and Recruitment} \textsc{SysCo} was recruited through a research consortium project, constituting convenience sampling~\cite{baltes2022sampling}. The organization had initiated organization-wide AI adoption in SE activities in early 2025. We use a pseudonym to refer to our case in this manuscript.

\textsc{SysCo} is a large, established European software development company with over 1,000 employees, 700 of whom are software engineers. The company develops and maintains long-lived products and provides bespoke development services across several business domains. Its engineering practices emphasize reliability, and the company takes pride in high standards. AI adoption was encouraged rather than mandated, supported by an internal knowledge sharing platform and activities. Engineers' use ranged from exploratory to agentic workflows, subject to customer requirements, compliance constraints, and evolving internal governance. The AI program director coordinated interview recruitment. Ten engineers accepted to participate.

Participation was voluntary. An invitation was circulated to software engineers, and the names of interested engineers were shared with the researcher. The invitation explained the purpose of the study and the conditions of participation, including anonymity both within the organization and in all research outputs. Before each interview, participants received a consent form setting out further conditions, namely the right to withdraw at any time, permission to record the interview, and the use of anonymized quotes in research publications. Ethical approval was obtained as per the first author's university requirements.

\paragraph*{Data Collection} Data collection took place during January--February 2026 at \textsc{SysCo}. Semi-structured interviews were preceded by stakeholder meetings to establish the organizational context, engineering workflows, and AI adoption contexts. Five stakeholder meetings were held in December 2025--January 2026\footnote{Only interviews were used in the analysis. Although meetings were audio-recorded and transcribed, the data was used to understand the context and not as direct empirical evidence (not in this paper).}. Interviews averaged 50 minutes and were conducted in English, online via Microsoft Teams, and were audio-recorded and transcribed. All interviews were conducted by the first author. The interview guide provided a common structure while allowing follow-up questions to explore concrete experiences, practices, and their underlying rationale (a detailed version is available in our shared documents package, Sect.~\ref{sec:shared}). 

\begin{table*}[!t]
\centering
\caption{Phase~I Participants, AI tools, and SE activities supported by AI. M = man, W = woman. Tenure and professional experience are in years. All participants are located in Denmark.}

\label{tab:participants}
\footnotesize
\renewcommand{\arraystretch}{1.0}
\setlength{\tabcolsep}{2pt}

\begin{tabular}{@{}llcclp{5cm}l@{}}
\toprule
\textbf{ID} & \textbf{Role} & \textbf{Tenure  } &
\textbf{Experience  } & \textbf{AI Tools} & \textbf{SE Activities} &
\textbf{Adoption in coding} \\
\midrule
\multicolumn{7}{@{}l}{\textsc{SysCo} ($n=10$)} \\
\midrule

P1(M)  & Senior Software Engineer & 4   & $\sim$4 & Claude Desktop, Claude Code & Full-stack coding & Agentic \\
P2(M)  & Software Engineer        &10    & 20       & Claude Code & Coding, documentation, requirements tracing & Agentic \\
P3(M)  & Technical Lead  & 7 & 15    & Claude Desktop, custom agents & Coding, code review & Agentic \\
P4(M)  & Lead Software Engineer   & 10   & 10 & Claude Code & Coding, code review & Agentic \\
P5(W)  & Automation Engineer & 3  & 3      & Claude Desktop, Claude Code & Test automation, debugging & Assistive \\
P6(M)  & Senior Software Engineer & 12   & 12      & Local models & Coding, refactoring, code review, documentation & Agentic \\
P7(M)  & Senior Software Engineer        & 10   & 14      & Claude Code, custom agents & Coding, debugging & Agentic \\
P8(M)  & Lead Software Engineer       & 9   & 20      & Claude Code & Performance optimization, code analysis & Agentic \\
P9(M)  & Lead Software Engineer   & 8    & 30      & Claude Code & Coding, code review & Delegation \\
P10(M) & Junior Software Engineer & $<$1 & $<$2    & Claude, Claude Code & Full-stack prototyping & Delegation \\

\bottomrule
\end{tabular}

\smallskip
\parbox{\textwidth}{\footnotesize
\textbf{Adoption:} \textbf{Agentic} (P1--P4, P6--P8): the agent implements within an explicit plan $\rightarrow$ review $\rightarrow$ accept loop, or the engineer builds agent pipelines with review gates. \textbf{Delegation} (P9--P10): tasks are handed over one at a time, mainly analysis, simpler tickets or boilerplate, and the engineer reviews each one, while complex work stays with them. \textbf{Assistive} (P5): AI supports work through review, gap-finding and patterned test code, while the engineer does the test design. All participants have used AI in their workflows for at least one year, since the company made the tools available.}

\end{table*}

\subsection{Phase II: Transferability Assessment}
\label{sec:phase2}

\begin{table*}[!thb]
\centering
\caption{Phase~II Participants, AI tools, and SE activities supported by AI. M = man, W = woman. Tenure and professional experience are in years. Industry is the main business domain of the participant's company, as per the interviews' data.}

\label{tab:phase2participants}
\footnotesize
\renewcommand{\arraystretch}{1.0}
\setlength{\tabcolsep}{2pt}

\begin{tabular}{@{}lp{3cm}ccp{4cm}llp{2.1cm}l@{}}
\toprule
\textbf{ID} & \textbf{Role} & \textbf{Tenure} &
\textbf{Experience} & \textbf{Industry} & \textbf{Org. Strategy} & \textbf{AI Tools} & \textbf{SE Activities} &
\textbf{Country} \\
\midrule

P11(M)  & Senior Software Engineer & 5  & 10 & Software development services  & Optional$^\dagger$ & Claude Code    & Coding      & UK \\
P12(W)  & Senior Software Engineer & 7  & 10 & Software development services  & Provided           & Claude Code    & Coding      & Germany \\
P13(M)  & Software Engineer        & 7  & 10 & Banking services               & Restricted         & Claude Code    & Prototyping & Netherlands \\
P14(M)  & Software Engineer        & 10 & 12 & Software development services  & Provided  & Claude Code    & Coding      & Germany \\
P15(M)  & DevOps Engineer          & 3  & 4  & Software development services  & Expected           & Claude Code    & Coding      & Portugal \\
P16(M)  & Lead Software Engineer   & 10 & 12 & Technology consulting services & Provided$^\dagger$ & Claude Code    & Coding      & Portugal \\
P17(M)  & Software Engineer        & 2  & 3  & Manufacturing automation       & Mandated           & GitHub Copilot & Coding      & Germany \\
P18(M)  & Lead Software Engineer   & 9  & 10 & Finance services               & Provided           & Claude Code    & Coding      & UK \\

\bottomrule
\end{tabular}

\smallskip
\parbox{\textwidth}{\footnotesize
\textbf{Adoption in coding:} For Phase~II, we selected engineers with agentic workflows. \textbf{Org. Strategy:} The organizational adoption strategy as inferred from the interviews. Optional = tools available, use left to the engineer. Provided = tools supplied organization-wide. Expected = use expected by the organization. Mandated = use required. Restricted = use limited to in-house models. $^\dagger$ = use capped by a monthly token budget.}

\end{table*}

\noindent Phase~I findings were derived from a single case study. To assess whether they hold beyond that setting, we conducted a second round of interviews with practitioners drawn from different organizations, domains, and countries. The aim was not to develop new themes but to examine whether the Phase~I themes resonate with practitioners outside the original contexts, and where they diverge from them~\cite{miles2010naturalistic,runeson2009guidelines}.

\paragraph*{Recruitment and vetting} We recruited participants through Prolific\footnote{\url{https://www.prolific.com}}. First, we used the platform's prescreening filters to target software engineers, employed full-time in a software development role, with at least 2 years of experience. Because online research platforms are vulnerable to participants misrepresenting their professional background, we vetted candidates following the procedure proposed by Alami et al.~\cite{alami2024you}, which recommends (1) iterative and controlled prescreening; (2) task-oriented and targeted questions; (3) AI detection; (4) qualitative assessment of responses; (5) additional layer of prescreening; and (6) fair/generous pay after qualification~\cite{alami2024you}. This is aligned with similar studies in SE, e.g.,~\cite{lambiase2026quantifying,de2026sustainability,ryan2026weak,alami2024understanding,alami2025accountability}. We invited ten candidates who passed vetting, and nine attended. Although we used the screening questionnaire to filter agentic coding use, during the interviews we verified this information through their explanation of their workflows. One participant's workflow did not appear to be ``agentic'', and the interview was therefore excluded from analysis. Table~\ref{tab:phase2participants} summarizes the characteristics of Phase~II participants.

\paragraph*{Data collection} Interviews took place online via Microsoft Teams in the first week of August 2026 and were audio-recorded with participants' consent. Unlike the exploratory nature of Phase~I interviews, the protocol was structured around the themes that emerged in Phase~I. For each theme, we first asked participants about their own experience without presenting our interpretation, and then asked questions aligned with Phase~I themes. Because the protocol was bounded by the Phase~I themes, 30 minutes proved sufficient to cover them. Participants received \pounds{}20 for participation. Detailed interview guides for Phases~I and II are available in the shared documents package (Sect.~\ref{sec:shared}).

\subsection{Data Analysis}
\label{sec:analysis}

\noindent Our analysis proceeded sequentially. Phase I developed themes inductively, while Phase II examined and refined them through deductive coding with openness to additional inductive insights.

\paragraph*{Phase I: Inductive Analysis}
We analyzed interview transcripts as they became available, following Miles et al.'s First and Second Cycle coding guidelines~\cite{miles2014qualitative,saldana2021coding}. During the First Cycle, we coded data segments pertinent to our RQs, proceeding interview by interview. The analysis commenced as soon as the transcript of a particular interview became available and before the next interview to monitor for saturation. Codes used descriptive, participant-grounded language, retaining participants' in-vivo expressions where possible. 

In the Second Cycle, we synthesized related First Cycle codes into Pattern Codes, identifying recurring themes through similarities and complementary meanings~\cite{miles2014qualitative}. We documented the mappings between coded excerpts, First Cycle codes, and the resulting themes, together with the analytical decisions underlying these groupings. The themes were developed from participants' accounts, with the RQs guiding analytical attention.

\paragraph*{Phase II: Deductive Analysis and Inductive Refinement}
To assess transferability, we coded the eight Phase~II interviews (P11--P18) against the Pattern Codes derived from Phase~I, while remaining open to new codes for data segments that did not fit. Most inductive codes fit an existing Pattern Code but added a nuance absent from Phase~I. Only three codes fell outside the codebook, all of which concerned hiring practices, which lie beyond the scope of this paper. Every Pattern Code was present in Phase~II. Those at the center of the reconstituted role transferred most strongly, as specifying before delegating, verifying everything and guarding what the agent cannot hold appeared in all eight interviews. The extensions show the same patterns taking different forms outside \textsc{SysCo}. Constrained access appeared as monthly token budgets and vendor contracts. Policy gaps appeared in consulting, where the client's AI policy overrides the employer's. AI also took the place of colleagues as the first point of consultation. The high share of extensions suggests that our model (Fig.~\ref{fig:sandwich}) holds beyond \textsc{SysCo}, but that the content of each layer is shaped by its local context. This is consistent with a transformation that has not yet settled.

To infer the relationships in the \emph{Sandwich Model}, we followed the causal network technique of Miles et al.~\cite{miles2014qualitative}, treating relationships as local explanations within our cases rather than as general causal claims. Each relationship was grounded in passages where participants themselves linked the layers, and was then examined for recurrence in Phase~II. We documented this analysis in our shared documents package (Sect.~\ref{sec:shared}).

\subsection{Research Trustworthiness}\label{sec:trust}

\noindent We implemented several techniques for trustworthiness, namely 1) \textit{saturation}, 2) \textit{member checking}, and 3) \textit{peer debriefing}.

\textit{Saturation.} For Phase~I, we assessed inductive thematic saturation~\cite{saunders2018saturation}, distinguishing between code saturation, when no new codes emerge, and meaning saturation, when no new insight into existing codes emerges~\cite{hennink2017code}. As Phase~I is a bounded case, its sample was determined by the participating engineers at \textsc{SysCo}, and saturation served as a check on the sufficiency of the data rather than as a stopping criterion. Phase~II was designed to assess transferability, not to reach saturation. Because it was coded against the Phase~I codebook, we instead report the extent to which its data exemplified the existing Pattern Codes, a form of a priori thematic saturation~\cite{saunders2018saturation}. Code saturation was reached early in Phase~I, as all Pattern Codes had emerged by the fifth interview, and no new Pattern Code appeared thereafter. Meaning saturation was approached but not fully reached, as later interviews continued to elaborate existing Pattern Codes. The full audit is available in our shared documents package.

\textit{Member checking.} In the first week of September 2026, we held two one-hour workshops with Phase~I participants, split between the two sessions, to gather feedback on the findings and to identify future interventions (outside the scope of this paper). Participants received a report summarizing the findings in advance. Both workshops were recorded. All Phase~I participants attended, and their feedback corroborated our interpretations, e.g., \emph{``I find this relatable''} (P4) and \emph{``I was happy to read that my colleagues are experiencing the same thing and not only me''} (P9). Participants noted that governance had been addressed since data collection but was \emph{``still not there yet''} (P9), consistent with our \textbf{RQ3} findings. No changes to the Pattern Codes were needed.

\textit{Peer debriefing.} The first author conducted the analysis. The second author then checked the First Cycle codes against the data to confirm their interpretation, and reviewed the Pattern Codes, commenting where he disagreed with their labels. Disagreements were minor and were resolved iteratively and asynchronously until both authors agreed.

\subsection{Shared Documents}\label{sec:shared}
\noindent To supplement our methodological decisions and the traceability from the RQs to data collection, we made detailed interview guides. Link available \href{https://doi.org/10.5281/zenodo.25414586}{here}\footnote{\url{https://doi.org/10.5281/zenodo.25414586}}. 

%% file: findings.tex
\section{Findings}
\label{sec:findings}

\begin{figure*}[t!]

  \centering
  \includegraphics[trim=0.5cm 0.50cm 0.6cm 0.50cm, clip, width=0.75\textwidth]{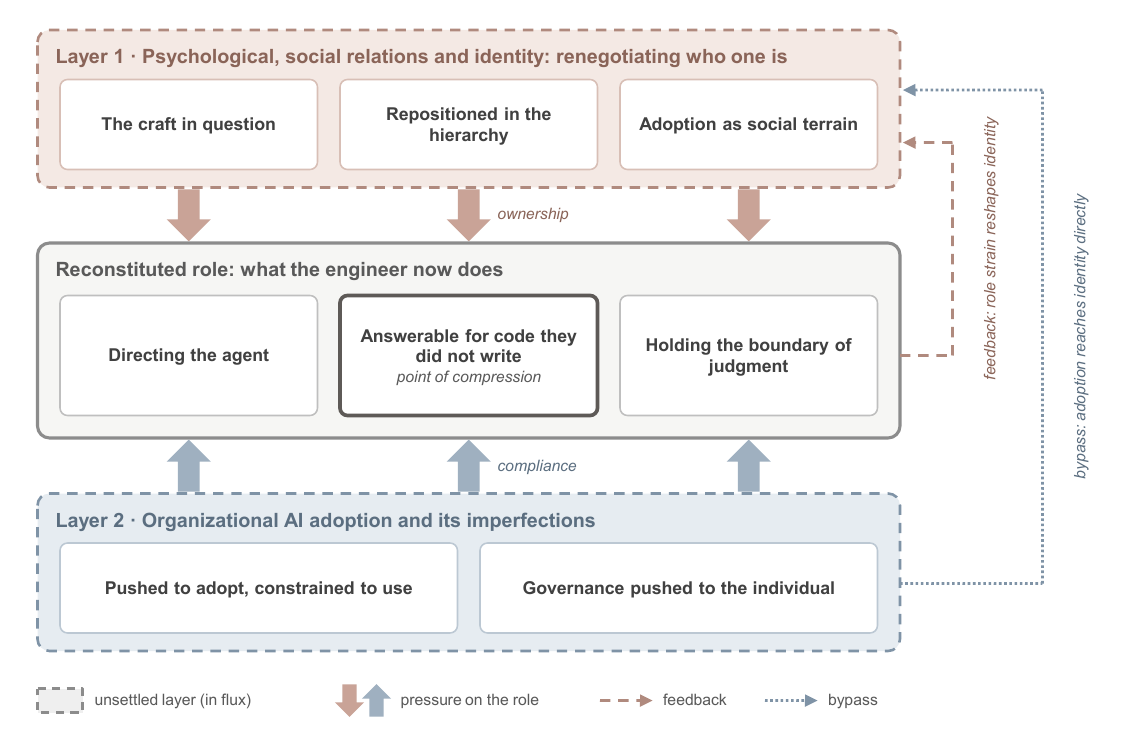}
  \caption{The Sandwich Model of role reconstitution in agentic coding.}
  \label{fig:sandwich}
  
\end{figure*}

\noindent Our analysis suggests that software engineers do not reconstitute their role in a vacuum. Instead, the reconstitution takes place under pressure from two directions, which we capture in what we call the \emph{Sandwich Model} (Fig.~\ref{fig:sandwich}). The upper layer is psychological, as engineers are renegotiating who they are as the craft they identified with is called into question, as they find themselves repositioned in the hierarchy, and as AI use becomes socially contested within teams (\textbf{RQ2}). The lower layer is organizational, formed by an AI adoption that pushes engineers to use agents while constraining the means to do so, and that devolves governance to the individual (\textbf{RQ3}). The layers also act on each other beyond the role, through a feedback path and a bypass path, which we point out where they arise. Between these layers sits the reconstituted role itself (\textbf{RQ1}), which consists of directing the agent, answering for code the engineer did not write, and holding the boundary of judgment. Neither outer layer has settled. Engineers are still coping and adapting, and their organizations are still working out what they want from AI. The role in the middle is therefore emerging, an arrangement that holds for now rather than an end state. We present the middle first, then each layer and the pressure it exerts.

\subsection{RQ1: Role Reconstitution}

\noindent In agentic coding, the engineer's role moves upstream. Engineers, in our study, stopped producing code and started producing the conditions under which the agent produces it, i.e., specifications, context, constraints and the orchestration of running agents. In this role, the engineer decides what to delegate, specifies it and steers the agent while it works, writing little of the code themselves. As P17 put it:

\begin{quote}
    \emph{``Right now, I barely do code. Barely. I just review it. [...] most of the time, like 95\% it's AI. I just check it''} (P17).
\end{quote}

\noindent Yet one thing did not move with the code. The engineers in our study remained accountable for code they no longer wrote, so every delegated change came back to them as something to review, understand and defend. The role was displaced, but accountability was not. P4 captured both sides of this paradox:

\begin{quote}
    \emph{``I always do line-by-line reviews. I'm responsible for the output. I'm worried that I will not be able to tell the garbage from the good code [...] the final product feels like something I didn't make [...] It's written by some machine that understood maybe part of what was in my head''} (P4).
\end{quote}

\noindent This accountability without authorship, which P11 tied to being \emph{``the one person that essentially commits it''}, turns review, rather than code generation, into the engineer's main workload. Code arrives faster than it can be understood, and reading a solution the engineer did not build costs more than building it would have. P6 described this asymmetry:

\begin{quote}
    \emph{``[It] would take you like a day to code and take like five minutes [with AI], but then you spend the whole day debugging, there's a big difference reading a solution and making a solution''} (P6).
\end{quote}

\noindent In Phase~II, engineers described the same shift, with the bottleneck moving from producing code to verifying it. As P16 put it:

\begin{quote}
    \emph{``The only bottleneck is now the developer reviewing the code. This is, generally, the bottleneck, plus, of course, retesting what was done''} (P16).
\end{quote}

\noindent To cope, engineers sized their delegation to their capacity to review it, keeping tasks and pull requests small enough to remain reviewable by themselves and their peers. This is more than a coping tactic. It shows that accountability also governs what engineers hand over in the first place. Because they remain answerable for the outcome, engineers hold the boundary of judgment, and holding it is an act of managing risk. For each task, they assess what could go wrong if the agent does it, and they make that assessment with two kinds of expertise the agent lacks, namely knowledge of the codebase, its architecture, conventions and hidden dependencies, and knowledge of the business domain, its rules, sensitive information and the intent behind requirements. On this basis, they decide what the agent may do, take the keyboard back when a task is uncertain or the agent fails, and keep for themselves the decisions whose consequences the agent cannot foresee. Holding this boundary is where the engineer's expertise now lies, as the human part of the work moves up the abstraction ladder. Engineers described this boundary work as supplying and protecting knowledge the agent does not have. P9 explained:

\begin{quote}
    \emph{``Ensuring that this little bit little corner hasn't been overlooked, or that I know that our users are doing it in some other way. [...] all this knowledge, which it [agent] doesn't have, and helping it, guarding it, setting it up is my new job''} (P9).
\end{quote}

\noindent Phase~II participants located the same limit in the business domain, which, unlike the code, cannot be read from the repository. As P11 put it:

\begin{quote}
    \emph{``You would need to have a lot of domain knowledge to know does this specific algorithm or this specific piece of data actually belong here or does it belong somewhere else? A lot of domain knowledge is not something that you could deduct out of the code or give to the agent [...] some of the knowledge stays with us we don't share it with agents''} (P11).
\end{quote}

These findings suggest that the engineer's work has moved from what was visible to what was not. Code was the visible product of engineering, the artifact that could be read, reviewed and attributed to its author. Behind it, however, engineers were always exercising judgment, deciding how a change fits the architecture, what the business rules demand and where a modification could do harm. Before agentic coding, this judgment was largely hidden behind the code engineers produced and was not directly recognized as the work itself. We argue that agents have exposed it. Once the agent writes the code, what remains for the engineer is precisely this judgment, expressed in directing the agent, verifying its output and holding the boundary of what it may do. This judgment still rests on skill, notably expertise in the codebase and in the business domain, and it is becoming the defining characteristic of the reconstituted role. For the engineers in our study, however, this shift was not only a change in what they do. It also unsettled who they are.

In Phase~I, three engineers (P5, P9 and P10) had not yet reached fully agentic workflows, yet they described a similar reconstitution. Even with partial delegation, P9 found himself \emph{``just more like the reviewer of it''}. This suggests that the reconstitution is driven less by the level of automation than by the shift in authorship that any delegation brings. Its intensity varied, however. P10, who had used AI since university, described a notably easier adoption than his colleagues.

\subsection{RQ2: Lived Reconstitution}

\noindent If \textbf{RQ1} describes what changed in the work, \textbf{RQ2} asks what that change felt like, and here the reconstitution becomes more personal. For some engineers, the change reached as far as their career, as P2 reflected, \emph{``we'll see in the end whether it's gonna make me leave or if I'll stay in this job.''} We found that engineers experienced the reconstitution in three directions, moving outward from the self. \emph{Within}, they confronted the craft in question and mourned the satisfaction of writing the code themselves, while working to relocate that satisfaction and preserve their competence. \emph{Above and below}, they found themselves repositioned in the hierarchy of software production, as the agent took the bottom rung, beneath the engineer, on which junior engineers had once learned their trade. \emph{Alongside}, they met adoption as social terrain. Although the case organization encouraged rather than mandated AI use, engineers still felt the pressure to adopt, and in the space between encouragement and pressure, adoption was negotiated through team norms rather than policy. We present each direction in turn.

\paragraph{Within: the craft in question} The first loss was one of meaning. Engineers in our study had found their satisfaction in making code, and with the agent making it, that satisfaction faded. P9 put it simply, \emph{``my problem is I really like coding, so having an LLM code for me is not really what I want.''} The loss was sharper still in Phase~II, where it reached the sense of purpose in the work itself:

\begin{quote}
    \emph{``I want to build it. I want to find a problem. I want to find a solution. I don't want to see someone else, just someone else's work and actually just, you know, check it''} (P12).
\end{quote}

\noindent Yet engineers also relocated their satisfaction. Some found new enjoyment in tooling and improving their own agents (P2), others delegated the boilerplate so they could keep \emph{``the exciting things''} for themselves (P10), and some rebuilt their sense of worth around what they could still offer beyond code. The second loss was one of understanding. As engineers wrote less, their grasp of their own code began to slip. P6 compared the experience to attending a lecture:

\begin{quote}
    \emph{``It is starting to slip when you do a lot of generation of code. Because again, you just read the code, you haven't really created this solution exactly yourself. I compare it to being at a lecture at university. When you're sitting there and listening and whatever the professor says to you, it's like, yeah, that makes a lot of sense. Of course, this is easy. And then you get a task in lab afterwards and you're like [...] You didn't understand the core of it''} (P6).
\end{quote}

\noindent Engineers relied on a mental model of their codebase to understand it, and that model was built largely through writing the code. As writing gave way to reading, the model began to erode. P4 described how losing track of the details led him to delegate even small changes, until it \emph{``can feel like I have maybe a less clear mental model of the system sometimes.''} As the model eroded, so did the engineers' confidence that they truly understood what they were working on. Here the reconstituted role feeds back into identity, as the strain of reviewing rather than writing unsettles the engineers' sense of competence (the feedback path in Fig.~\ref{fig:sandwich}). This creates a second paradox, in which engineers remain accountable for code they no longer fully understand. Phase~II participants described the same erosion:

\begin{quote}
    \emph{``Soon you'll just get into a problem where you don't know what's going on in the code [...] I feel like I lose some of my brain power from before where I was a lot quicker with understanding the code''} (P15).
\end{quote}

\noindent Engineers responded by deliberately preserving their edge. P6 set aside the first hours of each day for writing code by hand, while others valued the skills they had built before AI as the basis of their judgment. In Phase~II, P16 located this preservation in review itself, \emph{``If you just skim through and let it run, the skills will erode. This is 100\% true.''} Within the self, then, the reconstitution was neither simple loss nor easy adaptation, but an ongoing effort to hold on to meaning and competence while the work that once provided both moved to the agent.

\paragraph{Above and below: repositioned in the hierarchy} Delegating to an agent placed engineers in a supervisory position that many had never held. P1 described the reversal:

\begin{quote}
    \emph{``I have to have someone, an agent work for me essentially implementing this. So I have to really be good at controlling people before, whereas... [...] Where I was the bottom one, now there's one below me''} (P1).
\end{quote}

\noindent Engineers made sense of this position through hierarchical metaphors. The agent was \emph{``an impatient young colleagues''} who had to be slowed down (P8), or \emph{``like having 100 junior developers''} (P9), and in Phase~II \emph{``kind of like having a junior that you can basically push the tedious tasks to''} (P11). Yet if the agent now occupies the bottom rung, the junior engineers who once stood there lose the place where they learned their trade. Seniors in the case noticed juniors who could no longer explain the code they submitted (P9), and P6 warned that without investment in juniors, \emph{``the seniors are going to die at some point''}. In Phase~II, the same shift reached the relationship between seniors and juniors itself:

\begin{quote}
    \emph{``So, it has been, instead of, like, being with them and telling, hey, maybe you should do that, like, instead of mentoring, just reviewing more code''} (P14).
\end{quote}

\noindent Supervision thus extended beyond the agent to colleagues, as seniors reviewed a growing flow of their peers' AI-generated code (P9, P15). In Phase~II data, the agent even began to displace colleagues as the first point of consultation, with P13 turning to Claude \emph{``instead of asking help or the opinion or for my colleagues''}. How engineers related to the agent was thus inseparable from how they related to one another, which brings us to the social terrain of adoption.

\paragraph{Alongside: adoption as social terrain} Because AI use was encouraged rather than mandated, engineers did not adopt it in isolation but under the eyes of their colleagues, and adoption became something to be negotiated. Here the organizational strategy reaches identity directly, without passing through the role (the bypass path in Fig.~\ref{fig:sandwich}). For some, AI use carried a stigma. P1 described AI use as \emph{``still a bit of a taboo''} and observed how more senior, skeptical colleagues turned their failures with the tools into evidence against them:

\begin{quote}
    \emph{``More senior people. I hear them talk to each other about what input they gave and how bad an output it actually gave them. [...] Just to prove that it's bad''} (P1).
\end{quote}

\noindent The divides ran deeper than age. P3 distinguished engineers who are \emph{``truly engineers in their heart''} and \emph{``like to explore''} from \emph{``the more security minded types, where they see everything as a potential risk.''} Phase~II added divides around intensity of use (P15) and dependency on the tools (P17), but it also revealed a quieter change in the social environment itself, as the agent began to replace the exchanges through which colleagues once learned from one another:

\begin{quote}
    \emph{``No one's talking. We're just like, just go ask AI, just go speak to AI. [...] we're just going to AI and then giving people what the AI has said. And it's just like, yeah, it's not fun, right?''} (P15).
\end{quote}

\noindent Within this contested terrain, some engineers worked to make adoption collective rather than individual. They placed context files in the repository so that colleagues' agents would not \emph{``start from a big context and don't know''} (P1), shared skills for the team's internal tools (P10), and annotated their pull requests to make AI-generated code easier for peers to review (P16).

Across these three directions, our findings reveal a social fracturing of SE work. Between peers, the agent replaced the exchanges through which colleagues once helped and learned from one another. Engineers turned to the agent before their colleagues (P13), relayed its answers instead of talking (P15), and found themselves working alone even when together in the office (P15). Between seniors and juniors, the bond through which the profession reproduces itself weakened. Mentoring gave way to reviewing AI-generated code (P14), seniors could no longer gauge what juniors actually knew (P11), juniors struggled to explain the code they submitted (P9), and fewer junior positions were offered (P12). Within the culture of teams, AI use divided colleagues rather than uniting them, through taboo and blame (P1) and through divides of mindset, intensity of use and dependency on the tools (P3, P15, P17). Agentic coding thus reshapes not only the work of the individual engineer but also the social fabric in which that work was learned, shared and judged.

These findings locate \textbf{RQ2} in the upper layer of the \emph{Sandwich Model}. What engineers experienced \emph{within} is the psychological cost of adoption, the loss of meaning, satisfaction and understanding. What they experienced \emph{above and below} and \emph{alongside} is a disruption of identity, a changed position in the hierarchy and a professional self that must now be performed in front of peers who judge AI use differently. Beneath both lies a social fracturing, as the relationships through which engineers learned, helped and judged one another thinned. All three emerged in an adoption that was socially enacted rather than prescribed, so the pressure that engineers felt from this upper layer was shaped as much by their colleagues as by the technology itself.

\subsection{RQ3: Organizational Influences}

\noindent If \textbf{RQ2} describes the pressure from above, \textbf{RQ3} turns to the pressure from below. \textsc{SysCo} did not mandate AI adoption. Instead, it provided access to tools and encouraged engineers to experiment and share what they learned, an approach we refer to as \emph{experiment-and-share}. The organizations of Phase~II participants ranged from providing tools to expecting or mandating their use (P15, P17), and two capped each engineer's use with a monthly token budget (P11, P16) (see Table~\ref{tab:phase2participants}). Yet irrespective of the strategy, engineers in both phases experienced their organization's messaging about AI as pressure to adopt. Our data show that organizations concentrated on driving adoption while the means to support it lagged behind. Engineers were \emph{pushed to adopt but constrained in their use}, and because governance remained underdeveloped, it was \emph{pushed to the individual} engineer. These two dynamics form the lower layer of the \emph{Sandwich Model}, and we present each in turn.

\paragraph{Pushed to adopt but constrained in their use} Engineers felt the push to adopt clearly. As P6 put it, \emph{``I feel like they're pushing it a lot, and you need to use it''}. \textsc{SysCo} communicated an AI maturity model that set the goal of advanced use, and in doing so equated maturity with agentic adoption. Yet engineers reported that governance guidelines were either absent or ambiguous. Seen in the context of the case, this gap is not surprising. \textsc{SysCo} serves a broad portfolio of products and clients, each subject to its own regulations and compliance obligations, which makes a single, organization-wide governance framework difficult to define. Governance was therefore left to individual projects, and without guidance from the adoption strategy, projects in turn often left the decisions to their engineers. P2 questioned whether this burden should rest with individuals at all:

\begin{quote}
    \emph{``It is a difficult thing, to know whether are you doing something, are you breaking something [...] I don't think it's up to the individual user of AI. I think you also need some company stuff, policies and tools to, to prevent this from happening''} (P2).
\end{quote}

\noindent The constraints took many forms, from security clearance that ruled out cloud models and insufficient compute (P6) to missing permissions (P3) and licenses that had not yet arrived (P8). Engineers were left with a dilemma, \emph{``You can either ignore the rules, as some people are doing, or you could adhere to the rules and then kind of miss out on the AI agent era''} (P9). Phase~II showed the same pattern in other forms. P15's company \emph{``offers everyone [Claude Code] Pro subscription, and they're expected to use it now''}, while elsewhere use was capped by the budget itself:

\begin{quote}
    \emph{``Our client essentially has a certain amount of tokens dedicated for every single person. [...] after pretty much, I think, half a month, the tokens are all used up. And then from that point on, we basically have to fend for ourselves''} (P11).
\end{quote}

\noindent The contradiction was felt most sharply by engineers in compliance-sensitive domains, where credential rules, data restrictions and audit obligations were already binding. Engineers in earlier, prototype-phase work experienced it less as a contradiction than as an absence of norms they expected to take shape later (P10).

\paragraph{Governance pushed to the individual} In practice, governance was written and interpreted locally. P3 ended up writing the AI policy for his own team, and P9 noted that \emph{``every project working in [\textsc{SysCo}] needs to have an AI guideline telling us how we can use the AI''}. Where the rules were silent, engineers were left to guess. P7 was unsure whether a local model was allowed because it was \emph{``not explicitly mentioned anywhere''}, and he held back from sharing an experiment he suspected was prohibited. Nor was it clear who could settle such questions, \emph{``who has the final say on what can we do?''} (P9). Phase~II engineers carried the same burden. P11 had to follow the AI policy of his client rather than that of his employer, P17 decided for himself which tools could receive confidential data, and P18 taught himself the governance of the agent he used:

\begin{quote}
    \emph{``Understanding the AI governance as well is more of like, okay, if I actually ask this AI to do something like reverse engineer, something that's actually, you know, uncouth, I would say, and seeing exactly how it responds to that. [...] how to actually implement it for, you know, for better use within the organization as well''} (P18).
\end{quote}

\noindent These findings complete the \emph{Sandwich Model}. The upper layer stems from the ownership traditionally tied to code and its production, which engineers continue to carry even as the agent writes the code. The lower layer pushes responsibility beyond the engineers' authority, as governance that the organization has not defined falls to them by default. Where the two layers meet, the engineer is squeezed between them, answerable for code they did not write, and for rules nobody wrote down. Yet both layers remain unsettled, and as engineers and organizations adapt, the pressure they exert may ease. In the upper layer, some engineers were already reframing their role around the work that remains theirs:

\begin{quote}
    \emph{``Despite me not coding as much, I feel like the actual quality of the things that I work on is higher. [...] I can rather work on things that actually improve the architecture, for example''} (P11).
\end{quote}

\noindent The lower layer was also beginning to move. \textsc{SysCo} had formed a working group to define how engineers would work with agents (P7), and Phase~II organizations were also working on the compliance burden, for example by seeking agreements with vendors that would allow them to ease restrictions (P12, P16). By the time of our member checking, participants reported that governance was being addressed, though \emph{``still not there yet''} (P9). Until both layers settle, the squeeze remains. The agent may write the last line of code, but the engineer still answers for it.

%% file: discussion.tex
\section{Discussion, Implications \& Limitations}
\label{sec:discussion}

\noindent The \emph{Sandwich Model} describes how software engineers reconstitute their role under pressure from two directions. Read as a whole, it also reveals something about the profession itself. Agentic coding is opening fracture lines in SE practice, places where the structures that held the work together no longer fit the way the work is now done. Two stand out in our findings. The first runs through accountability, as engineers remain answerable for their work even as its implementation moves to agents. The second runs through the social terrain of engineering, as the relationships through which engineers learned, helped and judged one another are thinning, while agents take on functions previously fulfilled by colleagues.

\paragraph*{The accountability fracture}
Alami et al. identified code authorship as an important basis of developers' felt accountability~\cite{alami2024understanding,alami2025accountability}. Our findings show that this accountability was not displaced when agents began to produce the code. Considered alongside prior accountability research, our findings suggest two explanations. First, accountability is felt towards other humans or towards entities that humans represent~\cite{alami2025accountability}. Participants located answerability in their own acceptance and submission of the agent's output, through which the resulting code remained attributable to them. Second, code review, the four-eyes principle and pull-request attribution make engineers' contributions identifiable and subject to scrutiny. These practices continue to position the engineer as answerable for a change, even when its implementation is delegated to an agent. In the accounts examined here, accountability expectations persisted while the engineer's relationship to code production changed. The engineer absorbs this tension through the review burden and the squeeze described in the \emph{Sandwich Model}.

\begin{implicationbox}
\textbf{Redefine accountability for agentic work.} Review, attribution and sign-off still assume that the engineer wrote the code. Organizations should make explicit what engineers are accountable for when an agent writes it, and size delegation to what can realistically be reviewed.

\end{implicationbox}

Studies of automation help explain this tension. When an automated system acts, responsibility can fall on the human operator despite limited control, a pattern Elish calls the \emph{moral crumple zone}~\cite{elish2019moral}. Matthias described a \emph{responsibility gap}, concerning the attribution of responsibility for the actions of learning machines~\cite{matthias2004responsibility}. Our findings suggest that responsibility is assigned to the engineer by default, even where the understanding and authority needed to discharge it remain uncertain. Automation also leaves people with demanding monitoring tasks while weakening opportunities to exercise the skills those tasks require~\cite{bainbridge1983ironies}. This tension is reflected in engineers' accounts of reviewing code they no longer fully understand. \emph{\textbf{Repairing the accountability fracture therefore requires more than better review practices. It requires redefining what it means to be accountable for software that one did not write.}}

\begin{implicationbox}

\smallskip
\noindent \textbf{Govern before pushing adoption.} Maturity targets without clear rules, ownership of decisions and adequate access devolve compliance to individuals. Guidance should be specific, owned by someone accountable, and aligned with the level of adoption the organization asks for.

\end{implicationbox}

\paragraph*{The social fracture}
The second fracture runs through the upper layer of the \emph{Sandwich Model}. We found that the pressure engineers felt from this layer was shaped as much by their colleagues as by the technology. Agentic coding is also changing those collegial relationships, through which engineers learned, helped and judged one another. Our findings show this fracture in two forms. First, the agent displaced exchanges between peers. Second, it altered the relationship between seniors and juniors. In both forms, participants described agents taking on functions previously fulfilled through colleagues, such as the junior who takes the tedious tasks, the one \emph{``below me''}, and the first colleague one asks. Implementation support and consultation were increasingly delegated to agents, changing how engineers interacted with one another.

Two established lenses help explain why this matters. Barley's account shows how technological change reorganizes work through changes in role relations~\cite{barley1986technology}. Our findings suggest that agents reorganize such relations by changing whom engineers consult, supervise and learn from. Lave and Wenger showed that newcomers learn a practice through legitimate peripheral participation, including taking on manageable but consequential tasks~\cite{lave1991situated}. Some of these tasks are now delegated to agents, such as boilerplate and tests. Where this delegation occurs without alternative opportunities for participation, the pathway through which juniors develop expertise may weaken. \textbf{Repair therefore requires understanding how engineers will learn, help and judge one another as agents take on functions previously fulfilled by their colleagues.}

\begin{implicationbox}

\smallskip
\noindent \textbf{Design hybrid teams deliberately.} Agents now occupy positions that colleagues once held. Teams should create explicit spaces for juniors to learn and for peers to exchange knowledge, rather than leaving these to chance.
\end{implicationbox}

Our study has three main limitations. First, our participants were experienced, with an average of 13 years of professional experience in Phase~I and about 9 in Phase~II. Most formed their professional identity before AI entered their work, which may have shaped how they experienced the reconstitution, particularly the sense of loss we report under \textbf{RQ2}. We mitigated this partly by including less experienced engineers (P10 in Phase~I, P15 and P17 in Phase~II). Second, our study captures an ongoing transformation at a single point in time, and some findings may prove transient. We addressed this by treating the reconstitution as provisional rather than settled, and by building this into the \emph{Sandwich Model} itself. Our member checking, conducted about seven months after Phase~I data collection, found that participants still recognized the findings and that governance was still \emph{``not there yet''}, which suggests the patterns had not dissipated in the meantime. Third, our findings are weighted towards the case organization, which is inherent to a case study design. We mitigated this through Phase~II, which examined whether the patterns held for engineers in eight other organizations across four countries.

Despite these limitations, our study offers an in-depth account of role reconstitution in agentic coding, grounded in a real industrial setting and examined beyond it. Studying the transformation while it is still unfolding is not only a limitation but also a strength, because it captures how engineers experience the change before it settles into new norms, a moment that later studies will no longer be able to observe.

%% file: conclusion.tex
\section{Conclusion}
\label{sec:conclusion}

\noindent We sought to understand how software engineers reconstitute their role in agentic coding. The reconstitution is personal and professional, and it occurs under pressure from an identity in renegotiation above and an imperfect organizational adoption below, as captured in our \emph{Sandwich Model}. It made the engineering work behind coding more visible, as engineers shifted to specifying, delegating, evaluating and guarding the architecture. It is not cost-free. Engineers grieve their craft and see their teams fracture. The agent may write the last line of code, but the engineer still answers for it.

%% file: references.bib
@inproceedings{alami2024you,
  title={Are You a Real Software Engineer? Best Practices in Online Recruitment for Software Engineering Studies},
  author={Alami, Adam and Zahedi, Mansooreh and Ernst, Neil},
  booktitle={Proceedings of the 1st IEEE/ACM International Workshop on Methodological Issues with Empirical Studies in Software Engineering},
  pages={52--57},
  year={2024}
}

@book{miles2014qualitative,
  title={Qualitative data analysis: A methods sourcebook. 3rd},
  author={Miles, Matthew B and Huberman, A Michael and Salda{\~n}a, Johnny},
  year={2014},
  publisher={Thousand Oaks, CA: Sage}
}

@article{anthony2023collaborating,
  title={``Collaborating'' with AI: Taking a system view to explore the future of work},
  author={Anthony, Callen and Bechky, Beth A and Fayard, Anne-Laure},
  journal={Organization Science},
  volume={34},
  number={5},
  pages={1672--1694},
  year={2023},
  publisher={INFORMS}
}

@article{baltes2022sampling,
  author  = {Baltes, Sebastian and Ralph, Paul},
  title   = {Sampling in Software Engineering Research: A Critical Review and Guidelines},
  journal = {Empirical Software Engineering},
  year    = {2022},
  volume  = {27},
  number  = {4},
  pages   = {94},
  doi     = {10.1007/s10664-021-10072-8}
}

@inproceedings{alami2019affiliated,
  title={Affiliated participation in open source communities},
  author={Alami, Adam and Wasowski, Andrzej},
  booktitle={2019 ACM/IEEE International Symposium on Empirical Software Engineering and Measurement (ESEM)},
  pages={1--11},
  year={2019},
  organization={IEEE}
}

@book{saldana2021coding,
  title={The coding manual for qualitative researchers},
  author={Salda{\~n}a, Johnny},
  year={2021},
  publisher={SAGE}
}

@article{alami2025accountability,
  title={Accountability in code review: The role of intrinsic drivers and the impact of llms},
  author={Alami, Adam and Jensen, Victor Vadmand and Ernst, Neil A},
  journal={ACM Transactions on Software Engineering and Methodology},
  year={2025},
  publisher={ACM New York, NY}
}

@inproceedings{alami2024understanding,
  title={Understanding the building blocks of accountability in software engineering},
  author={Alami, Adam and Ernst, Neil},
  booktitle={Proceedings of the 2024 IEEE/ACM 17th International Conference on Cooperative and Human Aspects of Software Engineering},
  pages={153--163},
  year={2024}
}

@article{russo2024navigating,
  title={Navigating the complexity of generative ai adoption in software engineering},
  author={Russo, Daniel},
  journal={ACM Transactions on Software Engineering and Methodology},
  volume={33},
  number={5},
  pages={1--50},
  year={2024},
  publisher={ACM New York, NY}
}

@article{barley1986technology,
  author  = {Barley, Stephen R.},
  title   = {Technology as an Occasion for Structuring: Evidence from Observations of {CT} Scanners and the Social Order of Radiology Departments},
  journal = {Administrative Science Quarterly},
  volume  = {31},
  number  = {1},
  pages   = {78--108},
  year    = {1986}
}

@article{barke2023grounded,
  title={Grounded copilot: How programmers interact with code-generating models},
  author={Barke, Shraddha and James, Michael B and Polikarpova, Nadia},
  journal={Proceedings of the ACM on Programming Languages},
  volume={7},
  number={OOPSLA1},
  pages={85--111},
  year={2023},
  publisher={ACM New York, NY, USA}
}

@article{kemell2025still,
  title={Still just personal assistants?--A multiple case study of generative AI adoption in software organizations},
  author={Kemell, Kai-Kristian and Saarikallio, Matti and Nguyen-Duc, Anh and Abrahamsson, Pekka},
  journal={Information and Software Technology},
  volume={186},
  pages={107805},
  year={2025},
  publisher={Elsevier}
}

@book{yin2018case,
  title={Case study research and applications},
  author={Yin, Robert K},
  volume={6},
  year={2018},
  publisher={Sage Thousand Oaks, CA}
}

@article{runeson2009guidelines,
  title={Guidelines for conducting and reporting case study research in software engineering},
  author={Runeson, Per and H{\"o}st, Martin},
  journal={Empirical software engineering},
  volume={14},
  number={2},
  pages={131--164},
  year={2009},
  publisher={Springer}
}

@article{jensen2025managing,
  title={Managing expectations towards AI tools for software development: a multiple-case study},
  author={Jensen, Victor Vadmand and Alami, Adam and Bruun, Anders Rysholt and Persson, John Stouby},
  journal={Information Systems and e-Business Management},
  volume={23},
  number={4},
  pages={869--901},
  year={2025},
  publisher={Springer}
}

@article{hennink2017code,
  title={Code saturation versus meaning saturation: how many interviews are enough?},
  author={Hennink, Monique M and Kaiser, Bonnie N and Marconi, Vincent C},
  journal={Qualitative health research},
  volume={27},
  number={4},
  pages={591--608},
  year={2017},
  publisher={Sage Publications Sage CA: Los Angeles, CA}
}

@techreport{dora2025,
  author      = {DeBellis, Derek and Storer, Kevin and Beane, Matt and Fraser, Edward and Good, Ben and Kalliamvakou, Eirini and Kim, Gene and Villalba, Daniella},
  title       = {State of {AI}-assisted Software Development},
  institution = {DORA, Google Cloud},
  year        = {2025},
  url         = {https://services.google.com/fh/files/misc/2025_state_of_ai_assisted_software_development.pdf},
  note        = {Accessed: July 2026}
}

@inproceedings{fan2026help,
  title={When Help Hurts: Verification Load and Fatigue with AI Coding Assistants},
  author={Fan, Guangrui and Liu, Dandan and Pan, Lihu and Zhang, Rui},
  booktitle={Proceedings of the 2026 CHI Conference on Human Factors in Computing Systems},
  pages={1--25},
  year={2026}
}

@article{vella2026impact,
  title={The Impact of AI Coding Assistants on Software Engineering: A Longitudinal Study},
  author={Vella, Annie and Blincoe, Kelly},
  journal={arXiv preprint arXiv:2605.23135},
  year={2026}
}

@book{swebok2024,
  editor    = {Washizaki, Hironori},
  title     = {Guide to the Software Engineering Body of Knowledge
               ({SWEBOK} Guide), Version 4.0},
  publisher = {IEEE Computer Society},
  address   = {Piscataway, NJ, USA},
  year      = {2024},
  pages     = {413},
  url       = {https://www.computer.org/education/bodies-of-knowledge/software-engineering},
  urldate   = {2026-09-20}
}

@article{brooks1987no,
  author  = {Brooks, Frederick P.},
  title   = {No Silver Bullet: Essence and Accidents of Software Engineering},
  journal = {Computer},
  volume  = {20},
  number  = {4},
  pages   = {10--19},
  year    = {1987},
  doi     = {10.1109/MC.1987.1663532}
}

@article{naur1985programming,
  author  = {Naur, Peter},
  title   = {Programming as Theory Building},
  journal = {Microprocessing and Microprogramming},
  volume  = {15},
  number  = {5},
  pages   = {253--261},
  year    = {1985},
  doi     = {10.1016/0165-6074(85)90032-8}
}

@inproceedings{behroozi2020debugging,
  author    = {Behroozi, Mahnaz and Shirolkar, Shivani and Barik, Titus and Parnin, Chris},
  title     = {Debugging Hiring: What Went Right and What Went Wrong in the
               Technical Interview Process},
  booktitle = {Proceedings of the ACM/IEEE 42nd International Conference on Software
               Engineering: Software Engineering in Society (ICSE-SEIS)},
  year      = {2020},
  publisher = {ACM},
  doi       = {10.1145/3377815.3381372}
}

@inproceedings{behroozi2020stress,
  author    = {Behroozi, Mahnaz and Shirolkar, Shivani and Barik, Titus and Parnin, Chris},
  title     = {Does Stress Impact Technical Interview Performance?},
  booktitle = {Proceedings of the 28th ACM Joint Meeting on European Software
               Engineering Conference and Symposium on the Foundations of
               Software Engineering (ESEC/FSE)},
  year      = {2020},
  publisher = {ACM},
  doi       = {10.1145/3368089.3409712}
}

@inproceedings{marlow2013activity,
  author    = {Marlow, Jennifer and Dabbish, Laura},
  title     = {Activity Traces and Signals in Software Developer
               Recruitment and Hiring},
  booktitle = {Proceedings of the 2013 Conference on Computer Supported
               Cooperative Work (CSCW)},
  pages     = {145--156},
  year      = {2013},
  publisher = {ACM},
  doi       = {10.1145/2441776.2441794}
}

@inproceedings{marlow2013impression,
  author    = {Marlow, Jennifer and Dabbish, Laura and Herbsleb, Jim},
  title     = {Impression Formation in Online Peer Production:
               Activity Traces and Personal Profiles in {GitHub}},
  booktitle = {Proceedings of the 2013 Conference on Computer Supported
               Cooperative Work (CSCW)},
  pages     = {117--128},
  year      = {2013},
  publisher = {ACM},
  doi       = {10.1145/2441776.2441792}
}

@inproceedings{dabbish2012social,
  author    = {Dabbish, Laura and Stuart, Colleen and Tsay, Jason and Herbsleb, Jim},
  title     = {Social Coding in {GitHub}: Transparency and Collaboration
               in an Open Software Repository},
  booktitle = {Proceedings of the ACM 2012 Conference on Computer Supported
               Cooperative Work (CSCW)},
  pages     = {1277--1286},
  year      = {2012},
  publisher = {ACM},
  doi       = {10.1145/2145204.2145396}
}

@article{miles2010naturalistic,
  title={Naturalistic inquiry},
  author={Miles, Bart W and Jozefowicz-Simbeni, Debra M Hernandez},
  journal={The handbook of Social Work research method},
  pages={415--425},
  year={2010},
  publisher={Sage Publications Thousand Oaks}
}

@article{lambiase2026quantifying,
  title={Quantifying adoption: A SEM study of quantum software technology in software development},
  author={Lambiase, Stefano and De Lucia, Andrea},
  journal={Empirical Software Engineering},
  volume={31},
  number={3},
  pages={69},
  year={2026},
  publisher={Springer}
}

@article{de2026sustainability,
  title={Sustainability of machine learning-enabled systems: The machine learning practitioner’s perspective},
  author={De Martino, Vincenzo and Lambiase, Stefano and Pecorelli, Fabiano and Van Den Heuvel, Willem-Jan and Ferrucci, Filomena and Palomba, Fabio},
  journal={ACM Transactions on Software Engineering and Methodology},
  volume={35},
  number={7},
  pages={1--41},
  year={2026},
  publisher={ACM New York, NY}
}

@inproceedings{ryan2026weak,
  title={Weak programmers need not apply, LLMs welcome! Survey screening in the AI era},
  author={Ryan, Ita and Roedig, Utz and Stol, Klaas-Jan},
  booktitle={Proceedings of the 2026 IEEE/ACM 48th International Conference on Software Engineering},
  pages={2622--2634},
  year={2026}
}

@inproceedings{kumar2025ai,
  title={Why AI Agents Still Need You: Findings from Developer-Agent Collaborations in the Wild},
  author={Kumar, Aayush and Bajpai, Yasharth and Gulwani, Sumit and Soares, Gustavo and Murphy-Hill, Emerson},
  booktitle={2025 40th IEEE/ACM International Conference on Automated Software Engineering (ASE)},
  pages={432--444},
  year={2025},
  organization={IEEE}
}

@inproceedings{chen2026code,
  title={Code with me or for me? how increasing ai automation transforms developer workflows},
  author={Chen, Valerie and Talwalkar, Ameet and Brennan, Robert and Neubig, Graham},
  booktitle={Proceedings of the 2026 CHI Conference on Human Factors in Computing Systems},
  pages={1--19},
  year={2026}
}

@article{sarkar2025vibe,
  title={Vibe coding: programming through conversation with artificial intelligence},
  author={Sarkar, Advait and Drosos, Ian},
  journal={arXiv preprint arXiv:2506.23253},
  year={2025}
}

@article{park2026work,
  title={The Work Behind Delegation: A Framework for Supervising AI Coding Agents},
  author={Park, Yeon Su and Arvi, Nadia and Lee, Hae Ri and Lim, Sehoon and Ma, Qianou and Kim, Juho},
  journal={arXiv preprint arXiv:2609.24234},
  year={2026}
}

@article{choudhuri2026you,
  title={You Shall Not Pass! Where and Why Developers Draw The Line on AI Autonomy},
  author={Choudhuri, Rudrajit and Bird, Christian and Badea, Carmen and Gerosa, Marco and Sarma, Anita},
  journal={arXiv preprint arXiv:2607.00533},
  year={2026}
}

@inproceedings{feng2026junior,
  title={From Junior to Senior: Allocating Agency and Navigating Professional Growth in Agentic AI-Mediated Software Engineering},
  author={Feng, Dana and Yun, Bhada and Yi Wang, April},
  booktitle={Proceedings of the 2026 CHI Conference on Human Factors in Computing Systems},
  pages={1--24},
  year={2026}
}

@article{schmitt2025tensions,
  title={Tensions of Occupational Identity and Patterns of Identity Protection: Preliminary Insights on Generative AI in the Software Engineering Domain},
  author={Schmitt, Anuschka and Gajos, Krzysztof Z and Mokryn, Osnat},
  year={2025}
}

@inproceedings{tavantzis2026out,
  title={Out of Place in My Own Work: How Generative AI Displaces Software Engineers},
  author={Tavantzis, Theocharis and Lambiase, Stefano and Russo, Daniel},
  booktitle={20th International Symposium on Empirical Software Engineering and Measurement (ESEM 2026)},
  pages={9--1},
  year={2026},
  organization={Schloss Dagstuhl--Leibniz-Zentrum f{\"u}r Informatik}
}

@inproceedings{melegati2026role,
  title={Role and Identity Work of Software Engineering Professionals in the Generative AI Era},
  author={Melegati, Jorge},
  booktitle={Proceedings of the 19th International Conference on Cooperative and Human Aspects of Software Engineering},
  pages={138--142},
  year={2026}
}

@article{baird2021next,
  title={The next generation of research on IS use: A theoretical framework of delegation to and from agentic IS artifacts},
  author={Baird, Aaron and Maruping, Likoebe M},
  journal={MIS quarterly},
  volume={45},
  number={1},
  pages={315--341},
  year={2021},
  publisher={Management Information Systems Research Center, University of Minnesota}
}

@article{saunders2018saturation,
  title={Saturation in qualitative research: exploring its conceptualization and operationalization},
  author={Saunders, Benjamin and Sim, Julius and Kingstone, Tom and Baker, Shula and Waterfield, Jackie and Bartlam, Bernadette and Burroughs, Heather and Jinks, Clare},
  journal={Quality \& quantity},
  volume={52},
  number={4},
  pages={1893--1907},
  year={2018},
  publisher={Springer}
}

@article{elish2019moral,
  author  = {Elish, Madeleine Clare},
  title   = {Moral Crumple Zones: Cautionary Tales in Human-Robot Interaction},
  journal = {Engaging Science, Technology, and Society},
  volume  = {5},
  pages   = {40--60},
  year    = {2019}
}

@article{matthias2004responsibility,
  author  = {Matthias, Andreas},
  title   = {The Responsibility Gap: Ascribing Responsibility for the Actions of Learning Automata},
  journal = {Ethics and Information Technology},
  volume  = {6},
  number  = {3},
  pages   = {175--183},
  year    = {2004}
}

@article{bainbridge1983ironies,
  author  = {Bainbridge, Lisanne},
  title   = {Ironies of Automation},
  journal = {Automatica},
  volume  = {19},
  number  = {6},
  pages   = {775--779},
  year    = {1983}
}

@book{lave1991situated,
  author    = {Lave, Jean and Wenger, Etienne},
  title     = {Situated Learning: Legitimate Peripheral Participation},
  publisher = {Cambridge University Press},
  year      = {1991}
}

@article{wrzesniewski2001crafting,
  title={Crafting a job: Revisioning employees as active crafters of their work},
  author={Wrzesniewski, Amy and Dutton, Jane E.},
  journal={Academy of Management Review},
  volume={26},
  number={2},
  pages={179--201},
  year={2001}
}
